\pdfoutput=1
\documentclass[aps,pre,reprint,superscriptaddress,nofootinbib,longbibliography]{revtex4-2}

\usepackage[T1]{fontenc}
\usepackage[utf8]{inputenc}
\usepackage{amsmath,amssymb,mathtools}
\usepackage{graphicx}
\usepackage{booktabs}
\usepackage{siunitx}
\usepackage[hidelinks]{hyperref}
\usepackage{xurl}

\newcommand{\dd}{\mathrm{d}}
\newcommand{\ii}{\mathrm{i}}
\newcommand{\wt}{\tilde{\omega}}
\newcommand{\Hadj}{^{\mathsf{H}}}
\newcommand{\neff}{n_{\mathrm{eff}}}
\newcommand{\kCMT}{\kappa_{\mathrm{CMT}}}
\newcommand{\HE}{\ensuremath{\mathrm{HE}_{11}}}
\newcommand{\LP}{\ensuremath{\mathrm{LP}_{01}}}

\begin{document}

\title{From photonic crystal to differential geometry: metric-free discrete electrodynamics of a cylindrical fiber Bragg grating}
\author{G{\"o}kay G{\"o}kcan}
\affiliation{Pamukkale University, Engineering Faculty, Department of Computer Engineering, 20160 Pamukkale, Denizli, T{\"u}rkiye}
\author{Hasan O{\u{g}}uz}
\email[Contact author: ]{hasan.oguz@okan.edu.tr}
\affiliation{Department of Computer Technologies, Vocational School, {\.I}stanbul Okan University, 34959 Tuzla, {\.I}stanbul, T{\"u}rkiye}
\affiliation{Material Physics Simulation Laboratory, Department of Physics, Faculty of Science, Pamukkale University, 20160 Pamukkale, Denizli, T{\"u}rkiye}
\author{Ertan K{\"o}k}
\affiliation{Computational and Gravitational Physics Laboratory, Department of Physics, Faculty of Science, Pamukkale University, 20160 Pamukkale, Denizli, T{\"u}rkiye}
\author{Muzaffer Adak}
\affiliation{Computational and Gravitational Physics Laboratory, Department of Physics, Faculty of Science, Pamukkale University, 20160 Pamukkale, Denizli, T{\"u}rkiye}
\date{\today}

\begin{abstract}
We discuss the geometric formulation of a cylindrical fiber Bragg grating in terms of the exterior algebra. First we write Maxwell equations in the premetric form and express the material relations as $G=Y\star_g F$, where $g$ is the optical metric and $Y$ is the admittance. Then, by taking the affine connection of the laboratory to be flat and torsion-free, we describe the dielectric medium in terms of symmetric teleparallel geometry. For a static non-magnetic medium we obtain $W=Q-4P=\tfrac12\dd\ln\varepsilon$, where $Q$ and $P$ are the first and second traces of non-metricity, respectively. We show that $W$ is Weyl invariant when the affine connection is kept fixed and use it to rewrite the source-free Maxwell equations for smooth profiles. For a piecewise-constant permittivity this 1-form is supported at the material interfaces. Next we study the discrete formulation of the same problem on the cylindrical Yee lattice. By using the fields obtained from finite-difference time-domain simulations of a 200-period grating we reconstruct the discrete Hodge operators. The discrete Faraday and Ampère laws are satisfied to relative residuals below $5\times10^{-7}$. We find anisotropic averaging at radial interfaces and point sampling at axial interfaces. Finally we compare the numerical spectrum of the fundamental mode with coupled-mode theory and find that the dip-based estimates of the coupling constant agree with its value to within $0.6\,\%$.

\end{abstract}
\keywords{premetric electrodynamics, symmetric teleparallel geometry, non-metricity, Weyl invariance, discrete exterior calculus, finite-difference time-domain method, fiber Bragg grating}
\maketitle

\section{Introduction}\label{sec:intro}

A fiber Bragg grating is a periodic modulation of the core index of an optical fiber~\cite{hill1997} and can be regarded as a one-dimensional photonic crystal~\cite{frey2021}. A grating of period $\Lambda$ couples the forward fundamental mode to the backward one and reflects a narrow band around the Bragg wavelength
\begin{equation}\label{eq:bragg}
  \lambda_B = 2\,\neff\,\Lambda ,
\end{equation}
where $\neff$ is the effective index of the mode. Coupled-mode theory (CMT) describes the reflection with one coupling constant $\kappa$ and gives the peak reflectance $R=\tanh^2(\kappa L)$ of a uniform grating of length $L$~\cite{erdogan1997spectra}. Coupling into cladding modes~\cite{erdogan1997cladding} and the finite size of a real structure lie outside this single-mode picture. Full-wave simulation includes both, and brings a discretization error of its own. The transfer-matrix method has also been used to study the band structure of one-dimensional photonic crystals~\cite{cavalcanti2007}.

The finite-difference time-domain (FDTD) method on the Yee lattice~\cite{yee1966,taflove2005} is the standard full-wave tool; for long Bragg gratings it has been validated against measurements~\cite{rahimof2024} and combined with coupled-mode surrogate models~\cite{rahimof2025}. A cylindrical fiber Bragg grating is invariant under rotations about its axis, so its fields can be expanded in azimuthal harmonics $\exp(\ii m\varphi)$ and each order $m$ solved on a two-dimensional $(r,z)$ grid~\cite{oskooi2010}. The fundamental mode of a step-index fiber, \HE{} (\LP{} in the weakly guiding limit), carries $m=\pm1$~\cite{snyder1983}. In the axisymmetric sector $m=0$ the core modes are $\mathrm{TE}_{0n}$ and $\mathrm{TM}_{0n}$, all cut off below $V=2.405$.

The Yee scheme also has a geometric reading~\cite{weiland1977,bossavit1998,teixeira1999,hiptmair2001,desbrun2005,teixeira2014}. In premetric, or metric-free, electrodynamics~\cite{hehl2003} Maxwell's equations split into two conservation laws that need neither a metric nor material constants, and a constitutive law that carries both. On a lattice the conservation laws become incidence relations between cells, exact in integer arithmetic, and the constitutive law becomes a discrete Hodge star. The same split links optics to gravitation: for a suitable metric-type constitutive law, a dielectric determines an effective light cone and hence an optical spacetime geometry~\cite{gordon1923,plebanski1960,leonhardt2006,barcelo2011,delorenci2002,gibbons2011}; in dispersive media the analogy extends to horizons whose thermodynamics is set by the dispersion relation~\cite{oguz2026generalized}.

Metric-affine geometry, in which the metric and the connection are independent fields, gives a second reading of the optical metric~\cite{hehl1995}. Taken with the flat connection of the laboratory, the optical metric of a dielectric defines a symmetric teleparallel geometry, the setting of symmetric teleparallel gravity~\cite{nester1999,adak2018}, and, for the representative metric specified below, its non-metricity is supported at the material interfaces of the piecewise-constant index profile. The metric formulation of teleparallel geometries and the prospective application of symmetric teleparallel Maxwell models to photonic crystals were discussed in Refs.~\cite{adak2023gtmg,adak2023weyl}. Photonic crystals made of two optical materials have been modeled numerically as two-dimensional lattices of reduced rotational symmetry, as coupled-cavity waveguides and as solid-core fibers~\cite{yuksel2024enhanced,oguz2024effect,yuksel2025geometric}. Differential geometry has also been used to describe dislocations and disclinations in curved crystals~\cite{travesset2016}. Related curvature-free formulations of continuum defects were developed in Refs.~\cite{adak2025defects,adak2026defects}. These motivate the present optical construction, without identifying a dielectric interface with a conventional mechanical dislocation or disclination; teleparallel gravity has a premetric form of its own~\cite{itin2017,itin2018}.

The direction of the present study is from photonic crystal to differential geometry. Starting from the prescribed permittivity and permeability profiles, we construct the optical metric and admittance in Eq.~\eqref{eq:optical} and, with the chosen flat, torsion-free laboratory connection, obtain the corresponding symmetric teleparallel geometry. In the non-magnetic case, the Weyl-invariant combination of the two non-metricity traces in Eq.~\eqref{one-forms_under-weyl} relates the material inhomogeneity to geometry independently of the optical conformal representative. The discrete counterpart of this analysis concerns the constitutive Hodge operators on the cylindrical Yee lattice, reconstructed from the simulated fields.

One of our motivations is to study photonic crystals independently of their absolute length scale. For example, one may first perform scale-independent numerical calculations, then carry out experiments at the micrometre scale and finally fabricate the corresponding structure at the nanometre scale. For non-dispersive media Maxwell equations have the same dimensionless form at different length scales provided that the wavelength, the dimensions of the structure and the source and boundary data are scaled consistently while the material parameters are kept fixed. On the other hand, since the constitutive relation determines the optical metric only up to a conformal factor, we require the geometric formulation of Maxwell equations to be Weyl invariant at fixed affine connection.

Here we apply the split to FDTD simulations of a 200-period cylindrical fiber Bragg grating. For each azimuthal order the cylindrical Yee lattice defines a cochain complex satisfying the exact incidence identities, and the edge and face integrals of $E$ and $B$ are its cochains. Fields recorded on the solver's own lattice obey the discrete Faraday and Ampère laws to relative residuals below $5\times10^{-7}$. The same fields give, edge by edge, the Hodge star the solver uses. In the \HE{} sector the spectrum agrees with CMT for the vector \HE{} mode once the Yee phase error and the coupling into cladding modes are taken into account. The reconstructed star then defines a possible learning target for surrogate models in which the incidence identities preserve the conservation constraints for compatible discrete solutions.

\section{Theory and Methods}\label{sec:methods}

\subsection{Premetric electrodynamics and the optical metric}\label{sec:premetric}

The electric field $E$ and the magnetic induction $B$ form the field strength $F=B+E\wedge\dd t$, a 2-form on spacetime. The excitations $D$ and $H$ form the twisted 2-form $G=D-H\wedge\dd t$, and the charge and current densities form the twisted 3-form $J=\rho-j\wedge\dd t$. In these variables Maxwell's equations read~\cite{hehl2003}
\begin{equation}\label{eq:premetric}
  \dd F = 0, \qquad \dd G = J, \qquad G = \chi(F).
\end{equation}
The first equation contains Faraday's law and $\nabla\cdot B=0$, the second the Ampère--Maxwell law and Gauss's law. Neither needs a metric or a material constant, because $E$ and $B$ enter only through $F$, and $D$ and $H$ only through $G$. The geometry and the medium appear only in the constitutive map $\chi$.

The split of $F$ into $E$ and $B$ needs a time function $t$ and a vector field $\xi$ with $\dd t(\xi)=1$, for instance $\xi=\partial_t$ in adapted coordinates, and nothing else. Contraction with $\xi$ gives the electric 1-form, and the rest of $F$ is the magnetic 2-form,
\begin{equation}\label{eq:split}
\begin{gathered}
 E = -\iota_\xi F,\qquad B = F + \iota_\xi F\wedge\dd t,\\
 \iota_\xi B = 0 ;
\end{gathered}
\end{equation}
$G$ splits into $D$ and $H$ in the same way.

For a local and linear medium the constitutive tensor has 36 independent components, which split into a principal part (20), a skewon part (15) and an axion part (1)~\cite{hehl2003}. The principal and skewon parts fix a quartic Fresnel surface for the wave covectors, and the axion part drops out of the leading-order local Fresnel equation (a spatially varying axion can still influence propagation)~\cite{hehl2003,obukhov2000}. For the real, skewon-free, nondegenerate constitutive class considered here, a closure relation for the axion-free part yields a metric light cone~\cite{obukhov2000,obukhov1999}; under the corresponding regularity and hyperbolicity assumptions, absence of birefringence also determines a conformal metric~\cite{lammerzahl2004}.

Optical metrics have also been obtained from the constitutive relations of anisotropic media~\cite{obukhov2012nematic}. An isotropic medium with real scalar $\varepsilon$ and $\mu$ has neither skewon nor axion part. Its principal part is fixed by the refractive index $n$, which sets the light cone, and by the admittance $Y$, an overall factor that leaves the light cone unchanged. In units with $\varepsilon_0=\mu_0=c=1$,
\begin{equation}\label{eq:optical}
\begin{gathered}
 G = Y \star_{g} F,\qquad g = -\frac{\dd t^{2}}{n^{2}} + \dd\mathbf{x}^{2},\\
 n = \sqrt{\varepsilon\mu},\qquad Y = \sqrt{\varepsilon/\mu},
\end{gathered}
\end{equation}
where $\star_g$ is the Hodge star of the optical metric $g$~\cite{gordon1923,plebanski1960}, defined by $\alpha\wedge\star_g\beta=g(\alpha,\beta)\,\mathrm{vol}_g$ with the orientation $\dd t\wedge\dd x\wedge\dd y\wedge\dd z$ and signature $(-,+,+,+)$. On 2-forms in four dimensions the Hodge star depends only on the conformal class of $g$. The light cone therefore fixes $\star_g$, and $Y$ is an independent scalar; in premetric vacuum electrodynamics the same factor, promoted to a field, is the dilaton~\cite{hehl2008}. Because $\star_g$ is conformally invariant, no rescaling of the metric absorbs $Y$. The glass of the grating is non-magnetic, $\mu=1$, so $n=Y=\sqrt{\varepsilon}$.

\subsubsection{Variational and teleparallel formulation}
Let $s=\dd x^2+\dd y^2+\dd z^2$ be the Euclidean spatial metric of the laboratory, with spatial Hodge map $\star_s$. For the orientation and signature of Eq.~\eqref{eq:optical}, the four-dimensional Hodge map gives
\begin{equation}
\begin{gathered}
 \star_g(E\wedge\dd t)=n\star_s E,\\
 \star_g B=-n^{-1}(\star_s B)\wedge\dd t .
\end{gathered}
\end{equation}
Consequently $G=Y\star_g F$ reproduces the material relations
\begin{equation}
\begin{gathered}
 D=Yn\star_s E=\varepsilon\star_s E,\\
 H=\frac{Y}{n}\star_s B=\mu^{-1}\star_s B.
\end{gathered}
\end{equation}
Here twisted forms are identified using the chosen orientation. In the source-free region the local electromagnetic potential 1-form $A$, with $F=\dd A$, admits the Lagrangian 4-form
\begin{equation}
 L_M=-\tfrac12 F\wedge Y\star_g F.
\end{equation}
Keeping the optical metric and admittance fixed, variation of $A$ yields
\begin{equation}
\begin{gathered}
 \delta L_M=-\delta A\wedge\dd(Y\star_g F)\quad\mathrm{mod}\,\dd,\\
 \dd(Y\star_g\dd A)=0.
\end{gathered}
\end{equation}
The homogeneous equation follows from $\dd^2=0$. This action retains the $U(1)$ gauge invariance $A\mapsto A+\dd f$. The Hodge map transfers the optical geometry to the electromagnetic sector, while $Y$ accounts for the independent impedance information. In four dimensions $\star_g^2=-1$ on 2-forms, so $\chi^2=-Y^2\,\mathrm{id}$ with the orientation fixed. A pure metric Hodge map, even after a conformal rescaling, cannot reproduce arbitrary spatially varying admittance. For the non-magnetic dielectric considered here, $Y=n$ is determined by the same index profile as the chosen metric representative, but remains a necessary factor in the constitutive relation.

We now choose the symmetric teleparallel coincident gauge in laboratory Cartesian coordinates $x^\mu=(t,x,y,z)$, with affine connection 1-forms $\omega^\mu{}_{\nu}=0$. In the convention of Ref.~\cite{adak2023gtmg}, the Cartan structure equations give
 \begin{subequations}
     \begin{align}
        R^\mu{}_{\nu}&=\dd\omega^\mu{}_{\nu}+\omega^\mu{}_{\alpha}\wedge\omega^\alpha{}_{\nu}=0,\\
 T^\mu&=\dd(\dd x^\mu)+\omega^\mu{}_{\nu}\wedge\dd x^\nu=0,\\
 Q_{\mu\nu}&=-\tfrac12 Dg_{\mu\nu}=-\tfrac12\dd g_{\mu\nu}.
     \end{align}
 \end{subequations}
For the representative of Eq.~\eqref{eq:optical} the only nonzero coordinate component is $Q_{tt}=-n^{-3}\dd n$ in these coordinates. Equivalently, in the optical orthonormal coframe $\vartheta^0=n^{-1}\dd t$, $\vartheta^i=\dd x^i$, the connection has $\omega^0{}_0=\dd\ln n$ and all other components vanish, so $Q_{00}=-\dd\ln n$ and $Q=\eta^{ab}Q_{ab}=\dd\ln n$. For smooth non-magnetic profiles $Y=n$, the inhomogeneous equation can therefore be written $\dd\star_g F+Q\wedge\star_g F=0$. The trace 1-form $Q$ in this expression is determined by the index profile and is not an independent non-minimal electromagnetic coupling. These statements concern the specified metric representative and the chosen laboratory connection; a different conformal representative has the same Hodge map on 2-forms but generally different non-metricity.

\subsubsection{Weyl-invariant formulation using both non-metricity traces}
Let $X_a$ be the frame dual to $\vartheta^a$, let $\iota_a=\iota_{X_a}$, and raise frame indices with $\eta^{ab}$. In addition to the first trace $Q$, introduce the second trace $P$ of the non-metricity, and its trace-free part $\mathring Q_{ab}$ (see Ref.~\cite{adak2026defects} for the two traces),
\begin{equation}\label{trace_1-forms}
\begin{gathered}
 Q=\eta^{ab}Q_{ab},\qquad P=(\iota^a Q_{ab})\vartheta^b,\\
 \mathring Q_{ab}=Q_{ab}-\tfrac14\eta_{ab}Q .
\end{gathered}
\end{equation}
For the static optical representative of
Eq.~\eqref{eq:optical}, write $\alpha=\dd\ln n$.
Since $\alpha$ is spatial, $\iota_0\alpha=0$,
and the only nonzero $Q_{ab}$ is $Q_{00}=-\alpha$.
Thus
\begin{equation}\label{values_of_traces}
\begin{gathered}
 Q=\alpha,\qquad P=0,\qquad
 \mathring Q_{00}=-\frac34\alpha,\\
 \mathring Q_{ij}=-\frac14\delta_{ij}\alpha,\qquad
 \mathring Q_{0i}=0.
\end{gathered}
\end{equation}
The non-metricity is not of pure Weyl type wherever $\alpha\ne0$. Consider a local rescaling $g'=e^{2\sigma}g$, with $\vartheta'^a=e^\sigma\vartheta^a$, keeping the laboratory affine connection fixed as a geometric connection (its coordinate coefficients are unchanged). Its orthonormal-frame coefficients and contractions then transform as
\begin{equation}\label{orth_coeff_conts_trans}
 \omega'^a{}_b=\omega^a{}_b-\delta^a_b\dd\sigma,
 \qquad \iota'^a=e^{-\sigma}\iota^a .
\end{equation}
In particular, $T'^a=e^\sigma T^a=0$ and $R'^a{}_b=R^a{}_b=0$. It follows that
\begin{align}
 Q'_{ab}&=Q_{ab}-\eta_{ab}\dd\sigma, & Q'&=Q-4\dd\sigma, \nonumber \\
 P'&=P-\dd\sigma, & \mathring Q'_{ab}&=\mathring Q_{ab}.\label{trace_transforms}
\end{align}
Hence the one-form
\begin{equation}\label{one-forms_under-weyl}
\begin{gathered}
 W:=Q-4P=-4(\iota^a\mathring Q_{ab})\vartheta^b,\\
 W'=W
\end{gathered}
\end{equation}
is invariant under this Weyl transformation. Up to overall normalization, it is the unique invariant constant-coefficient linear combination of these two traces. Although $P=0$ in the original static optical representative, it is generally nonzero in other conformal representatives. In the entire conformal class of this static optical metric at the fixed laboratory connection, $W=\dd\ln n$. For example, choosing $\sigma=\tfrac14\ln n$ sets $Q'=0$ but gives $P'=-\tfrac14\dd\ln n$; the same nonzero $W$ is recovered entirely from the second trace.

For the non-magnetic medium, $Y=n$ and $W=\dd\ln Y$; thus the source-free Maxwell equations for smooth profiles admit the equivalent form
\begin{equation}\label{source-free_maxwell}
 \dd F=0,\qquad \dd\star_g F+W\wedge\star_g F=0 .
\end{equation}
With $F'=F$ and $Y'=Y$, the identity $\star_{g'}F=\star_g F$ in four dimensions makes both these equations and $L_M$ Weyl invariant. The earlier $Q$-only expression is recovered in the representative for which $P=0$. The invariant expression is not an independent non-minimal coupling: its equivalence to the constitutive equation requires $W=\dd\ln Y$. In particular, a static isotropic magnetic medium instead has $\dd\ln Y=W-\dd\ln\mu$. For a general teleparallel geometry $W$ need not be exact, and even where it is exact the admittance requires an overall normalization. The third Bianchi identity gives $DQ_{ab}=R_{(ab)}=0$, with $R_{ab}=\eta_{ac}R^c{}_b$. Since $Q=\dd\ln n$ and $P=0$ in the static optical representative, $\dd Q=\dd P=\dd W=0$ there and in every smooth Weyl-related representative at fixed laboratory connection. Here $\dd W=0$ follows from the explicit static optical profile, not from $R^a{}_b=0$ alone. At discontinuities one must use the weak equation $\dd(Y\star_g F)=0$, not multiply a distributional $W$ by a discontinuous field. This construction fixes neither the affine connection from electromagnetic data alone nor a dynamical gravitational equation.

In cylindrical coordinates the optical line element is
\begin{equation}
 g=-n(r,z)^{-2}\dd t^2+\dd r^2+r^2\dd\varphi^2+\dd z^2 .
\end{equation}
The same laboratory affine connection has nonzero coordinate components $\omega^r{}_{\varphi}=-r\dd\varphi$, $\omega^\varphi{}_r=\dd\varphi/r$, and $\omega^\varphi{}_{\varphi}=\dd r/r$ for $r>0$. Thus the radial metric factor $r^2$ alone does not produce laboratory non-metricity. Setting all connection coefficients to zero in the cylindrical chart would define a different affine connection, rather than merely express the Cartesian coincident gauge in new coordinates.

For the sharp index steps, the above geometric relations are understood via smooth positive index profiles approaching the piecewise-constant profile; $\dd\ln n$ tends to $[\ln n]\,\delta(u)\dd u$ at an interface $u=0$ with the jump taken in the increasing-$u$ direction. The Maxwell equations themselves are imposed in weak form: in the absence of surface sources the pullbacks of $F$ and $G$ to the interface agree on both sides. This gives the usual continuity of tangential electric and magnetic fields and normal fluxes. It avoids undefined products of discontinuous coefficients and distributions. The optical geometry is an effective background here, not a solution of gravitational field equations, and the independent affine connection does not enter the minimally coupled Maxwell action directly.

\subsubsection{Physical scale invariance}
The Weyl transformation at fixed laboratory connection is distinct from the similarity transformation of a non-dispersive optical device. If all physical lengths and times are multiplied by a constant $a>0$, the scaled medium has $\varepsilon_a(a\mathbf{x})=\varepsilon(\mathbf{x})$ and $\mu_a(a\mathbf{x})=\mu(\mathbf{x})$. With the corresponding frequency $\omega_a=\omega/a$ and geometrically scaled source and boundary conditions, Maxwell's equations have the same dimensionless form. In particular $\Lambda_a=a\Lambda$, $L_a=aL$, $\lambda_{B,a}=a\lambda_B$ and $\kappa_a=\kappa/a$, so $\kappa L$ and the corresponding normalized reflection and transmission are invariant. For the static non-magnetic optical pair, the dilation $\Phi_a:\mathbf{x}\mapsto a\mathbf{x}$ also satisfies $\Phi_a^*W_a=W$, since $W_a=\dd\ln n_a$. Dispersion, loss with a fixed material frequency scale, or unscaled boundary parameters can break this physical similarity.

\subsection{Discrete complex on the cylindrical Yee lattice}\label{sec:complex}

To study the above formulation numerically we pass from the continuous to the discrete exterior calculus on a spatial lattice. By integrating a differential $k$-form over the oriented $k$-cells of the lattice we obtain a $k$-cochain. By Stokes' theorem the exterior derivative of a form corresponds to the coboundary of its cochain~\cite{hiptmair2001,desbrun2005,schwalm1999,twining2012}. Thus in a compatible discretization the identity $\dd^2=0$ is preserved and the metric-free part of Maxwell equations can be written independently of the discrete constitutive operators. In the following we apply this procedure to the cylindrical Yee lattice.

On the Yee lattice the components of $E$ sit on the edges of the primary grid and those of $B$ on its faces. $H$ and $D$ sit on the edges and faces of the dual grid, shifted by half a cell. Each dual edge crosses one primary face, and each dual face is crossed by one primary edge~\cite{yee1966,teixeira1999}. Integrating $E$ along an edge gives the 1-cochain $e$, and integrating $B$ over a face gives the 2-cochain $b$; $h$ and $d$ are the corresponding cochains on the dual grid. These integrals carry no metric. The vector components that a solver stores do: converting them to cochains brings in the edge lengths and the face areas, with their factors of $r$. Table~\ref{tab:cochains} lists the placement and the conversion for one azimuthal order, per radian, on a grid with nodes at $r=ph$ and $z=qh$. $D$ and $H$ take the positions of $E$ and $B$.

\begin{table*}[t]
  \centering
  \caption{Components of $E$ and $B$ on the cylindrical Yee lattice for one azimuthal order, with $h=\Delta r=\Delta z$. Positions are in units of $h$; cochains are per radian.}
  \label{tab:cochains}
  \begin{tabular}{@{}llll@{}}
    \toprule
    Component & Cell & Position $(r,z)$ & Cochain \\
    \midrule
    $E_r$       & $r$-edge                & $(p+\tfrac12,\,q)$           & $h\,E_r$ \\
    $E_\varphi$ & $\varphi$-edge          & $(p,\,q)$                    & $ph\,E_\varphi$ \\
    $E_z$       & $z$-edge                & $(p,\,q+\tfrac12)$           & $h\,E_z$ \\
    $B_r$       & face normal to $r$      & $(p,\,q+\tfrac12)$           & $ph^2\,B_r$ \\
    $B_\varphi$ & face normal to $\varphi$ & $(p+\tfrac12,\,q+\tfrac12)$ & $h^2\,B_\varphi$ \\
    $B_z$       & face normal to $z$      & $(p+\tfrac12,\,q)$           & $(p+\tfrac12)\,h^2\,B_z$ \\
    \bottomrule
  \end{tabular}
\end{table*}

With time dependence $\exp(-\ii\omega t)$ and leapfrog time step $\Delta t$, the discrete Maxwell equations read
\begin{gather}
  \begin{gathered}
  \dd_1 e = \ii\wt\, b, \qquad \dd_2 b = 0,\\
  \dd_1\Hadj h = -\ii\wt\, d + j,
  \end{gathered}\label{eq:dmaxwell}\\
  d = \star_\varepsilon\, e, \qquad h = \star_{\mu^{-1}}\, b, \label{eq:dconst}
\end{gather}
where
\begin{equation}\label{eq:leapfrog}
  \wt = \frac{2}{\Delta t}\,\sin\frac{\omega\,\Delta t}{2}
\end{equation}
is the frequency seen by the leapfrog scheme. Here $\dd_0$, $\dd_1$ and $\dd_2$ are the incidence matrices of the primary grid (gradient, curl and divergence), and the dual grid uses their Hermitian adjoints. The incidence matrices record only which cells bound which, and with what orientation; lengths, areas, factors of $r$ and material constants all sit in the two Hodge stars.

For a field of azimuthal order $m$ every $\varphi$-derivative becomes a multiplication by $\ii m$. Each sector is then a complex on the half-plane $r\ge0$, and its incidence matrices have entries $0$, $\pm1$ and $\pm\ii m$, all Gaussian integers. The identities
\begin{equation}\label{eq:dd}
  \dd_1\,\dd_0 = 0, \qquad \dd_2\,\dd_1 = 0
\end{equation}
therefore hold exactly in Gaussian-integer arithmetic on the unrestricted product complex away from the axis. To see the algebra explicitly, let $\delta_r,\delta_z$ be the unscaled oriented coboundaries in the $r,z$ directions on their respective staggered spaces. With the face ordering $(r,\varphi,z)$ and compatible orientations, the Fourier-reduced interior operators are
\begin{equation}\label{fourier-interior_op.}
\begin{gathered}
\dd_0=\begin{pmatrix}\delta_r\\\ii m\\\delta_z\end{pmatrix},\quad
\dd_1=\begin{pmatrix}0&-\delta_z&\ii m\\\delta_z&0&-\delta_r\\-\ii m&\delta_r&0\end{pmatrix},\\
\dd_2=\begin{pmatrix}\delta_r&\ii m&\delta_z\end{pmatrix}.
\end{gathered}
\end{equation}
The mixed coboundaries commute on the product grid and $\ii m$ is scalar multiplication, so both products in Eq.~\eqref{eq:dd} vanish algebraically. The azimuthal factor is a Fourier derivative, not a finite difference between angular cells. A restriction at a boundary or the axis must preserve this complex; the interior proof by itself is not a proof for a solver-specific reduced matrix.  For $\wt\ne0$, any $b$ obtained from the discrete Faraday law satisfies $\dd_2b=0$. With the compatible dual incidence signs and Gauss constraint $\dd_0\Hadj d=\rho_d$ (where $\rho_d$ denotes the signed charge cochain associated with the chosen dual orientation), applying $\dd_0\Hadj$ to the Ampère law gives $\dd_0\Hadj j=\ii\wt\rho_d$. In a time-domain update the Gauss constraints must hold initially and are then propagated by these identities. The static case requires the constraints separately.

The cohomology of a sector depends on $m$. On the tube excluding the axis, with absolute cohomology and open ends in $z$, the $m=0$ Betti numbers are $(1,1,0,0)$; with periodic $z$ at $k_z=0$ they become $(1,2,1,0)$. The nonzero Fourier sectors are acyclic for the unrestricted de Rham complex. Indeed, Cartan's identity $\dd\iota_{\partial_\varphi}+\iota_{\partial_\varphi}\dd=\mathcal{L}_{\partial_\varphi}$ reduces to $\ii m\,\mathrm{id}$ on the $m$th Fourier sector, so $(\ii m)^{-1}\iota_{\partial_\varphi}$ is a contracting homotopy for $m\ne0$. The corresponding reduced product-grid complex admits the analogous algebraic contraction. This is a Fourier-sector statement, not nontrivial monodromy around the circle, since $\exp(2\pi\ii m)=1$ for integral $m$. Acyclicity removes nontrivial cohomology classes, not exact gauge transformations of a potential. The treatment of the axis and imposed boundary conditions must be specified separately for the actual numerical complex. TE and TM fields decouple only for $m=0$, where $(E_\varphi,B_r,B_z)$ and $(E_r,E_z,B_\varphi)$ form separate subcomplexes.

For comparison, the axis-inclusive solid cylinder has absolute Betti numbers $(1,0,0,0)$ with open ends and $(1,1,0,0)$ with periodic $z$ at $k_z=0$. These continuum values do not specify the ranks of a boundary-constrained numerical complex. For such a complex the dimension of its $k$th cohomology is $\dim C^k-\operatorname{rank}\dd_k-\operatorname{rank}\dd_{k-1}$. The axis is a coordinate degeneracy. A smooth field with azimuthal dependence $\exp(\ii m\varphi)$ has the continuum regularity orders
\begin{equation}\label{eq:axis}
  E_z,\, H_z = O(r^{|m|}), \qquad E_\perp,\, H_\perp = O(r^{\,||m|-1|}).
\end{equation}

More precisely, smooth fields in the $m$th Fourier sector satisfy $E_r\pm\ii E_\varphi=O(r^{|m\pm1|})$ and $E_z=O(r^{|m|})$, with analogous relations for $H$. For $m=\pm1$ this gives $E_\varphi(0)=\ii m E_r(0)$ and $H_\varphi(0)=\ii m H_r(0)$ as continuum limits. These are regularity conditions on field components, not identities between staggered samples at different radii.

In particular, $e_\varphi=0$ and $b_r=0$ at the axis as geometric cochains, even when a transverse field component is finite and nonzero. For $m\ne0$, a regular scalar 0-cochain and the axial 1-cochain also vanish there. These constraints define a subcomplex of the formal product-grid complex: the azimuthal and axial components of $\dd_0 v$ at the axis are $\ii m v$ and $\delta_z v$, while the radial component of $\dd_1 e$ is $\ii m e_z-\delta_z e_\varphi$. They obey the stated zero constraints (for $m=0$, $v$ and $e_z$ need not vanish). More generally, if $I_k$ embeds reduced cochains into the full space and $\dd_k I_k=I_{k+1}\widehat d_k$, then injectivity implies $\widehat d_{k+1}\widehat d_k=0$. This is a sufficient algebraic condition for a compatible axis reduction, not an identification of the solver's actual axis stencil. A finite stored transverse field on the axis is a limiting field variable, not a nonzero integral over a collapsed edge; the length-to-area ratios in Eq.~\eqref{eq:star} apply only to nondegenerate cells.

When each edge couples only to its own dual face, the stars are diagonal on nondegenerate cells,
\begin{equation}\label{eq:star}
\begin{gathered}
 [\star_\varepsilon]_{ee} = \varepsilon_e\,\frac{|\tilde\sigma_e|}{|\sigma_e|},\\
 [\star_{\mu^{-1}}]_{ff} = \mu^{-1}_f\,\frac{|\tilde\sigma_f|}{|\sigma_f|},
\end{gathered}
\end{equation}
where $\sigma_e$ is edge $e$ and $\tilde\sigma_e$ its dual face, $\sigma_f$ is face $f$ and $\tilde\sigma_f$ its dual edge, and the bars denote a length or an area per radian. The primary lengths are $h$, $ph$ and $h$ for $r$-, $\varphi$- and $z$-edges, and the areas of their dual faces are $(p+\tfrac12)h^2$, $h^2$ and $ph^2$. Dual faces are truncated at the axis, at the outer radius and at the open ends in $z$. The numbers $\varepsilon_e$ and $\mu^{-1}_f$ are the constitutive data of the solver, reconstructed in Sec.~\ref{sec:star}. In the frequency domain the PML acts as an anisotropic, complex-valued medium~\cite{chew1994,teixeira1997}. It enters only the Hodge stars, as a non-Hermitian constitutive patch, and leaves the incidence matrices unchanged.

The discrete operators in Eq.~\eqref{eq:star} include both the Euclidean cell geometry and the electromagnetic material coefficients. They are therefore constitutive Hodge operators rather than discretizations of a bare four-dimensional metric Hodge map alone. In particular, radial subpixel smoothing is direction dependent, while the underlying bulk optical metric of Eq.~\eqref{eq:optical} is isotropic. No exact identification of the interface-averaged operators with a single optical metric is assumed.

For a local lossless medium with positive-definite symmetric permittivity and permeability and no magnetoelectric terms, write a candidate optical metric as $g=-N^2\dd t^2+\gamma_{ij}\dd x^i\dd x^j$ with $N>0$ and $\gamma=\det(\gamma_{ij})$. In a common Cartesian laboratory basis, $G=Y\star_g F$ implies
\begin{equation}\label{eq:metric_compatibility}
\begin{gathered}
 \varepsilon^{ij}=\frac{Y\sqrt{\gamma}}{N}\gamma^{ij},\qquad
 (\mu^{-1})_{ij}=\frac{YN}{\sqrt{\gamma}}\gamma_{ij},\\
 \varepsilon^{ik}(\mu^{-1})_{kj}=Y^2\delta^i_j.
\end{gathered}
\end{equation}
Conversely, if the last condition holds for $Y>0$, the conformal representative $N=1$, $\boldsymbol\gamma=(\det\boldsymbol\varepsilon/Y^2)\boldsymbol\varepsilon^{-1}$ reproduces both material tensors. Thus proportionality of the tensors is necessary and sufficient within this constitutive class. Under a Weyl rescaling $N\mapsto e^\sigma N$, $\gamma_{ij}\mapsto e^{2\sigma}\gamma_{ij}$, both material tensors are unchanged. The test is local and requires tensors reconstructed in the same spatial basis at the same point; it is not a matrix product of the two Yee stars, which act on different cochain spaces.

For a uniform physical dilation with $h_a=ah$, $\Delta t_a=a\Delta t$ and fixed $m$, the incidence matrices are unchanged while Eq.~\eqref{eq:star} gives $(\star_\varepsilon)_a=a\star_\varepsilon$ and $(\star_{\mu^{-1}})_a=a^{-1}\star_{\mu^{-1}}$ on corresponding nondegenerate cells. Also $\tilde\omega_a=\tilde\omega/a$. With identical field-component amplitudes, $e_a=ae$, $\mathbf{h}_a=a\mathbf{h}$, $b_a=a^2 b$ and $d_a=a^2 d$ (here $\mathbf{h}$ denotes the magnetic excitation cochain). The source-free discrete equations therefore have the same similarity property, provided the axis treatment and absorbing boundary parameters are scaled consistently. This is an algebraic prediction, not a reported additional FDTD run.

\subsection{Device geometry and FDTD simulation protocol}\label{sec:device}

\begin{figure*}[t]
  \centering
  \includegraphics[width=0.53\textwidth]{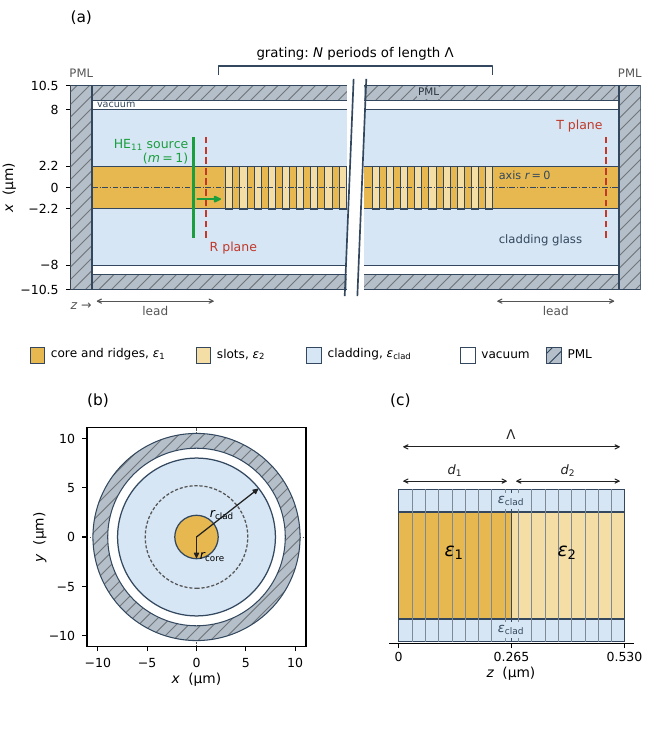}
  \caption{The cylindrical fiber Bragg grating. (a)~Meridional section ($x$--$z$), $z$ not to scale: $\varepsilon_1$-core leads, $N$ periods of ridge ($d_1$) and slot ($d_2$), glass cladding, vacuum gap and PML; green line and arrow: \HE{} source plane and direction; red dashed lines: reflection (R) and transmission (T) flux planes. (b)~Cross-section, to scale; dashed circle: extent of the source and of the flux planes. (c)~One period in the $r$--$z$ plane; thin lines: lattice planes, $h=(1/32)$~\si{\micro\metre}. Dimensions and material values are listed in Table~\ref{tab:params}.}
  \label{fig:structure}
\end{figure*}

The device is a step-index silica fiber whose core is modulated over $N=200$ periods (Fig.~\ref{fig:structure}, Table~\ref{tab:params}). The core has radius \SI{2.2}{\micro\metre} and permittivity $\varepsilon_1=2.1556$ (index 1.4682) in the leads and in the ridges of the grating, and the slots have $\varepsilon_2=2.11$. Ridge and slot have equal lengths $d_1=d_2=\SI{0.265}{\micro\metre}$, so the period is $\Lambda=\SI{0.53}{\micro\metre}$ and the grating length $L=\SI{106}{\micro\metre}$. The cladding ($\varepsilon=2.0851$, index 1.444) ends at $r=\SI{8}{\micro\metre}$, where the glass meets vacuum. A \SI{1}{\micro\metre} vacuum gap separates it from a \SI{1.5}{\micro\metre} perfectly matched layer (PML), which closes the domain in $r$ and in $z$.

\begin{table*}[t]
  \centering
  \caption{Parameters of the cylindrical fiber Bragg grating (upper block), of the computation (middle block) and coupled-mode values for the vector \HE{} mode of the averaged grating fiber, whose core permittivity is $\bar\varepsilon=(\varepsilon_1+\varepsilon_2)/2$ (lower block).}
  \label{tab:params}
  \begin{tabular}{@{}ll@{}}
    \toprule
    Quantity & Value \\
    \midrule
    core permittivity in leads and ridges, $\varepsilon_1$ (index) & 2.1556 (1.4682) \\
    slot permittivity, $\varepsilon_2$ (index) & 2.11 (1.4526) \\
    cladding permittivity, $\varepsilon_{\mathrm{clad}}$ (index) & 2.0851 (1.4440) \\
    outer medium & vacuum, $\varepsilon=1$ \\
    core radius $r_{\mathrm{core}}$; cladding radius $r_{\mathrm{clad}}$ & \SI{2.2}{\micro\metre}; \SI{8}{\micro\metre} \\
    ridge and slot lengths, $d_1=d_2$; duty cycle & \SI{0.265}{\micro\metre}; 0.5 \\
    period $\Lambda$; number of periods $N$; length $L$ & \SI{0.53}{\micro\metre}; 200; \SI{106}{\micro\metre} \\
    index step $\Delta n=n_1-n_2$; numerical aperture of the leads & 0.0156; 0.2655 \\
    normalized frequency $V$ at $\lambda_B$: leads; grating section & 2.387; 1.963 \\
    \midrule
    azimuthal orders $m$ & 1; 0 \\
    source for $m=1$; $m=0$ & \HE{} mode; on-axis $E_z$ point \\
    resolution $1/h$; Courant number $S$ & 32 points per \si{\micro\metre}; 1/2 \\
    vacuum gap; PML thickness in $r$ and $z$ & \SI{1}{\micro\metre}; \SI{1.5}{\micro\metre} \\
    cell radius & \SI{10.5}{\micro\metre} \\
    cell length in $z$: spectra; field recording & \SI{129}{\micro\metre}; \SI{121}{\micro\metre} \\
    lead length: spectra; field recording & \SI{10}{\micro\metre}; \SI{6}{\micro\metre} \\
    \HE{} source plane; source extent & $z=\SI{-55}{\micro\metre}$; $r\le\SI{5.2}{\micro\metre}$ \\
    flux planes, reflection; transmission & $z=\SI{-54}{\micro\metre}$; $z=\SI{62}{\micro\metre}$ \\
    \midrule
    effective index $n_{\mathrm{eff}}$; group index $n_g$ & 1.45059; 1.46136 \\
    Bragg wavelength $\lambda_B$ & \SI{1537.63}{\nano\metre} \\
    band edges at the zone boundary & \SI{1533.84}{\nano\metre}; \SI{1541.44}{\nano\metre} \\
    coupling constant $\kappa$ & \SI{0.01475}{\per\micro\metre} \\
    $\kappa L$; peak reflectance $\tanh^2(\kappa L)$ & 1.564; 0.839 \\
    \bottomrule
  \end{tabular}
\end{table*}

At the Bragg wavelength the normalized frequency is $V=2.387$ in the leads and $1.963$ in the grating section, whose core permittivity averages to $\bar\varepsilon=2.1328$. Both values lie below 2.405, so \HE{} is the only core-guided mode at that wavelength. The spectra of Sec.~\ref{sec:spectrum} are computed in the $m=1$ sector. There the next core modes, $\mathrm{EH}_{11}$ and $\mathrm{HE}_{12}$, are cut off at $V=3.832$, which the leads reach only below \SI{958}{\nano\metre}. The $m=0$ sector contains $\mathrm{TE}_{01}$ and $\mathrm{TM}_{01}$, cut off at $V=2.405$; they are guided in the leads only below \SI{1526}{\nano\metre} and in the grating section only below \SI{1255}{\nano\metre}.

We solve Maxwell's equations with MEEP 1.34~\cite{oskooi2010} in cylindrical coordinates at fixed $m$. The grid has 32 points per micrometer ($h=(1/32)$~\si{\micro\metre}) and Courant number $S=1/2$, so $\Delta t=h/2$. Units are $c=1$ with a length unit of \SI{1}{\micro\metre}, so one time unit is \SI{3.34}{\femto\second}.

For spectral runs, the source is the vector \HE{} eigenmode of the lead fiber in the $m=1$ sector, imposed through its $E_r$ and $E_\varphi$ components over $r\le\SI{5.2}{\micro\metre}$ at $z=\SI{-55}{\micro\metre}$ with a broadband pulse. Reflection and transmission at 500 frequencies follow from the overlap of the fields with this eigenmode on the planes $z=\SI{-54}{\micro\metre}$ and $z=+\SI{62}{\micro\metre}$, normalized to a reference simulation without the grating. A projection on the mode, unlike the power flux through a disk, separates the guided mode from cladding and radiation fields. The CMT reference values in Table~\ref{tab:params} are evaluated with the vector \HE{} mode of the averaged grating fiber (core permittivity $\bar\varepsilon=2.1328$). Its coupling constant $\kCMT$ agrees to $0.24\,\%$ with the scalar estimate $\kappa=2\Gamma\Delta n/\lambda_B$, which is the coupling constant $\pi\Gamma\,\delta n_1/\lambda_B$ of a sinusoidal index modulation of amplitude $\delta n_1$~\cite{erdogan1997spectra} evaluated with the first Fourier amplitude $\delta n_1=2\Delta n/\pi$ of the square-wave profile, where $\Delta n=n_1-n_2=0.0156$ and $\Gamma$ is the fraction of modal power in the core.

For Hodge-star extraction, four field-recording simulations ($m=0$ and $m=1$, each with and without the grating) accumulate discrete Fourier transforms of the fields at four frequencies directly on the Yee lattice at every time step (avoiding MEEP's default decimation, which breaks the discrete identities at about $10^{-5}$), using an on-axis $E_z$ source for $m=0$. Each run stops once the field at a probe point decays by $10^9$ (1550 time units for the $m=1$ grating and 500 without a grating), and the recorded components are converted to the cochains $e$, $b$, $h$ and $d$ via Table~\ref{tab:cochains}. Edge permittivities $\varepsilon_e$ are determined both from MEEP's $D/E$ ratio and independently from the discrete Ampère law ($\dd_1\Hadj h$ away from sources), with $\mu_f^{-1}$ obtained analogously from $h$ and $b$.

The band edges of the infinite grating were computed separately with the same scheme on a single period, with Bloch-periodic boundary conditions in $z$ at $k_z=\pi/\Lambda$, in the $m=1$ sector and with the core, slot and cladding permittivities, core radius and duty cycle of Table~\ref{tab:params}. The glass cladding extends into a radial PML of thickness \SI{1.5}{\micro\metre} (cell radius \SI{9.5}{\micro\metre}), so the cell contains no glass--vacuum interface. The grid spacing is chosen so that one period contains an integer number of cells, 10, 18 and 34 at 18.87, 33.96 and 64.15 points per micrometer, of which 5, 9 and 17 lie in the slot; both slot faces then lie $h/4$ from the nearest lattice planes. As for the finite grating, $S=1/2$ and subpixel smoothing is applied. Two point current sources in the core, polarized along $r$ and $\varphi$ and driven by a Gaussian pulse centered at the CMT Bragg frequency, excite the cell. Harmonic inversion~\cite{mandelshtam1997} of the fields at four points in the cell identifies the long-lived resonances below the cladding light line, and a separable least-squares fit of two damped modes to 32 snapshots of all six field components refines the two band-edge frequencies (relative fit residual 0.37 to $0.39\,\%$). Both band-edge modes have quality factors $Q\ge2\times10^{5}$. Enlarging the cladding radius from 8 to \SI{12}{\micro\metre} or the PML from 1.5 to \SI{3}{\micro\metre} changes their frequencies by at most $1.6\times10^{-6}$ in relative terms.

A reduced version of the FDTD computation was repeated with MEEP~1.34 on a compute node of the Altay cluster of the National Center for High Performance Computing of Turkey (UHeM) (AMD EPYC~7742, RHEL~9) and with MEEP~1.33 and~1.34 on a local workstation (AMD Ryzen~7~5700X, Ubuntu Linux); the results agreed in every residual and spectral value to a relative difference of $1.7\times 10^{-14}$, and the sector operators were bit-identical.

\section{Results}\label{sec:results}

\subsection{Discrete conservation laws on solver data}\label{sec:fieldlaws}

Table~\ref{tab:checks} collects the checks on the four field-recording simulations. The assignment of the recorded arrays to Yee positions is unambiguous: shifting the arrays that sit on integer $z$-planes by one layer, the only alternative, raises the Faraday residual by more than six orders of magnitude. With the correct assignment the discrete Faraday and Ampère laws hold to $4.6\times10^{-7}$ or better. The ratio of the two sides of the Faraday law equals the leapfrog factor $\ii\wt$ to $2.5\times10^{-8}$. The reconstructed inverse permeability is 1 outside the PML, and the diagonal-model residual of the permittivity stays at the level of the field-law residuals.

\begin{table*}[t]
  \centering
  \caption{Exactness checks on the four field-recording simulations ($m=0$ and $1$, with and without the grating). Residuals are relative Euclidean norms $\lVert a-\alpha b\rVert/\lVert a\rVert$ of the two sides $a$ and $b$ of a law, with the scalar $\alpha$ fitted by least squares, over interior cells away from sources and absorbing layers; maxima over simulations and recorded frequencies unless a percentile is given.}
  \label{tab:checks}
  \begin{tabular}{@{}ll@{}}
    \toprule
    Check & Result \\
    \midrule
    \parbox[t]{0.62\linewidth}{\raggedright\strut Yee-position assignment: margin over a one-layer shift\strut} & $>6$ orders of magnitude \\
    discrete Faraday law & $4.6\times10^{-7}$ \\
    discrete Ampère law & $6.6\times10^{-8}$ \\
    deviation of the Faraday ratio from $\ii\wt$ & $2.5\times10^{-8}$ \\
    inverse permeability against 1, 99th percentile & $1.7\times10^{-7}$ \\
    \parbox[t]{0.62\linewidth}{\raggedright\strut diagonal-model residual (one frequency-independent value per edge), away from interfaces, 99th percentile\strut} & $3.1\times10^{-7}$ \\
    \parbox[t]{0.62\linewidth}{\raggedright\strut sector complexes, $m=0$ and $1$ at 32 and 64 points per \si{\micro\metre}: $\dd_2\dd_1=0$, Betti numbers $(1,1,0,0)$ for $m=0$ and $(0,0,0,0)$ for $m=1$, TE/TM decoupling\strut} & hold exactly \\
    \bottomrule
  \end{tabular}
\end{table*}

The residuals stay well above round-off, and their pattern points to the finite length of the recorded transforms. A simulation ends with some field still in the cell. Finite-time discrete Fourier transforms introduce endpoint terms whose phases depend on frequency; their absolute magnitude for a single endpoint is independent of frequency, but interference between endpoints and the relative residual normalization need not be. The $m=1$ simulation with the grating fits this picture: it rings down three times as long as the $m=1$ simulation without the grating (1550 against 500 time units), because the fields near the band edge decay slowly, and its Faraday residual is about 40 times larger. The residual is also flat across the four recorded frequencies ($5.4\times10^{-8}$ to $6.6\times10^{-8}$), which is consistent with an endpoint contribution. The different run lengths alone do not establish a bound on accumulated round-off in a relative residual. The largest residuals belong to the $m=0$ simulations, which hold no guided mode and where field lingers in the glass rod.

\subsection{Reconstructed discrete Hodge star}\label{sec:star}

\begin{figure*}[t]
  \centering
  \includegraphics[width=0.89\textwidth]{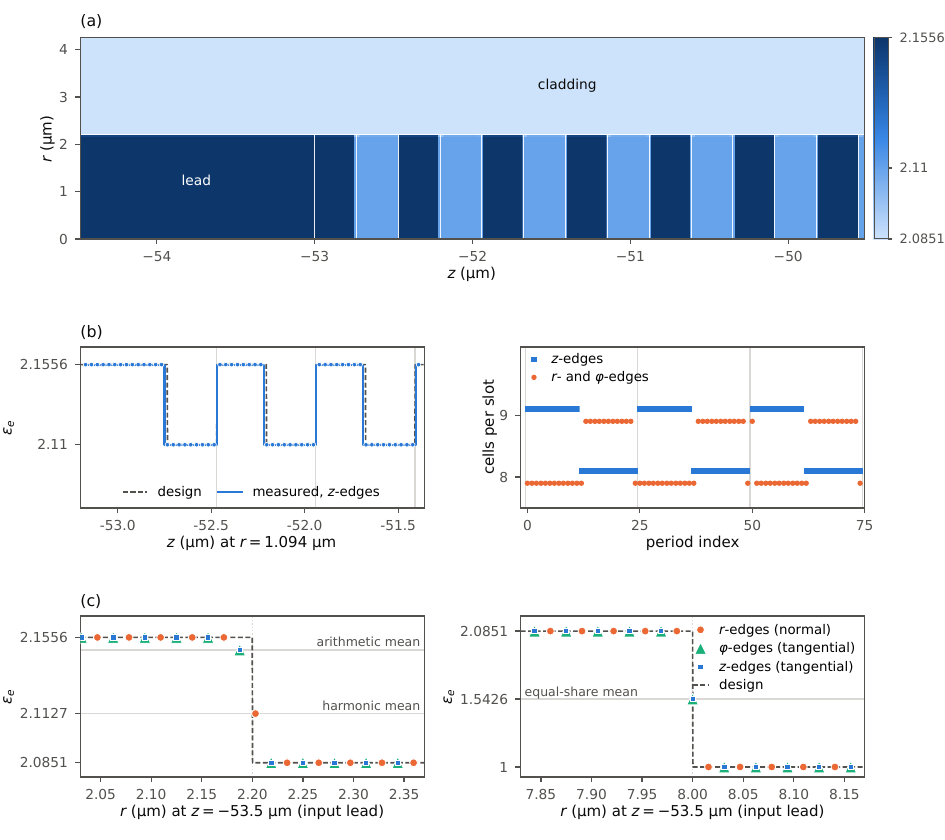}
  \caption{Reconstructed Hodge star of the $m=1$ simulation with the grating, obtained from the discrete Ampère law. (a)~Permittivity on the $z$-edges at the input end of the grating; white lines: design faces. (b)~Along $z$ in the core: reconstructed $z$-edge values and design (left); cells per slot for the $z$-edges and for the $r$- and $\varphi$-edges over the first 75 of the 200 periods, vertical lines every 25 periods (right). (c)~Along $r$ in the input lead at the core boundary (left) and at the glass--vacuum boundary (right), for $r$-, $\varphi$- and $z$-edges; dashed: design; horizontal lines: fraction-weighted harmonic and arithmetic means (left) and the equal-share mean (right) of the adjacent permittivities.}
  \label{fig:star}
\end{figure*}

The reconstructed star is a discrete Hodge operator in the sense of Ref.~\cite{hiptmair2001}. Away from interfaces it equals the design permittivity, departing from it only on edges next to a material boundary (Fig.~\ref{fig:star}), where the two interface orientations behave differently.

This is a reconstruction of the constitutive data used by the numerical solver, not an independent measurement of the physical material. The interface dependence in Fig.~\ref{fig:star} separates the prescribed dielectric profile from grid-dependent averaging and sampling effects.

The reconstruction assumes the diagonal form of Eq.~\eqref{eq:star}: each edge value is the ratio of one excitation cochain to one electric cochain, both taken from the recorded fields. One field vector per frequency does not identify a general constitutive operator, but the four recording frequencies, at the CMT Bragg wavelength, at the two CMT band edges (Table~\ref{tab:params}) and at \SI{1561.64}{\nano\metre} outside the stop band, test the diagonal form. One frequency-independent value per edge, fitted by least squares, reproduces the excitation cochains at all four to a relative residual of $3.1\times10^{-7}$ away from interfaces and $1.5\times10^{-6}$ on interface edges (99th percentiles; Table~\ref{tab:checks}). Off-diagonal or nonlocal parts would in general make this ratio frequency dependent, since the field pattern changes with frequency. With the agreement of the two sectors, the test narrows the class of operators consistent with the data without excluding small off-diagonal or nonlocal parts.

Interfaces normal to $r$ follow the first-order anisotropic averaging rule of subpixel smoothing~\cite{farjadpour2006,kottke2008}. The core boundary lies at $70.4\,h$. There the radial edge whose cell lies $40\,\%$ in the core carries the fraction-weighted harmonic mean of the core and cladding permittivities, 2.1127. The tangential $z$- and $\varphi$-edges, whose cells lie $90\,\%$ in the core, carry the weighted arithmetic mean, 2.1486. Both values agree with the rule to better than $2\times10^{-5}$. The glass--vacuum boundary falls on the lattice plane $r=256\,h$. Its tangential edges carry 1.5426, the arithmetic mean for equal shares, and its radial edges, whose cells lie wholly on one side, carry 2.0851 or 1.

The grating faces, normal to $z$, are point-sampled instead. Because $d_1=d_2=8.48\,h$, each ridge and slot covers 8 or 9 cells. Over the 200 slots the $z$-edges give 104 slots of 8 cells and 96 of 9, which is exactly a point sample of the design. The $r$- and $\varphi$-edges, half a cell away in $z$, give 108 slots of 8 cells and 92 of 9, departing from a point sample only at slot faces that lie exactly on a lattice plane, where MEEP and a floating-point point sample break the tie differently at 7 of the 16 such faces. The offsets of the faces from the lattice planes repeat every 25 periods ($424\,h$), governing how the Yee scheme reflects at planar interfaces~\cite{hirono2000,christ2006,makarov2025}. Subpixel smoothing was applied in these simulations, and the reconstructed star shows its effect at the interfaces normal to $r$, while the grating faces normal to $z$ are point-sampled. Why the solver leaves these faces unsmoothed is not established here. The present simulations include no recording with smoothing switched off, which would show whether the $z$-normal values depend on it.

The star does not depend on the sector. The real part of MEEP's $D/E$ is identical on all $2.1\times10^{6}$ $r$- and $z$-edges evaluated in both the $m=0$ and the $m=1$ simulations with the grating, and the stars obtained from the discrete Ampère law in the two simulations agree to $1.5\times10^{-4}$ at worst and $2.4\times10^{-7}$ at the 99th percentile.

\subsection{\texorpdfstring{\HE{}}{HE11} spectrum and coupled-mode comparison}\label{sec:spectrum}

\begin{figure*}[t]
  \centering
  \includegraphics[width=0.89\textwidth]{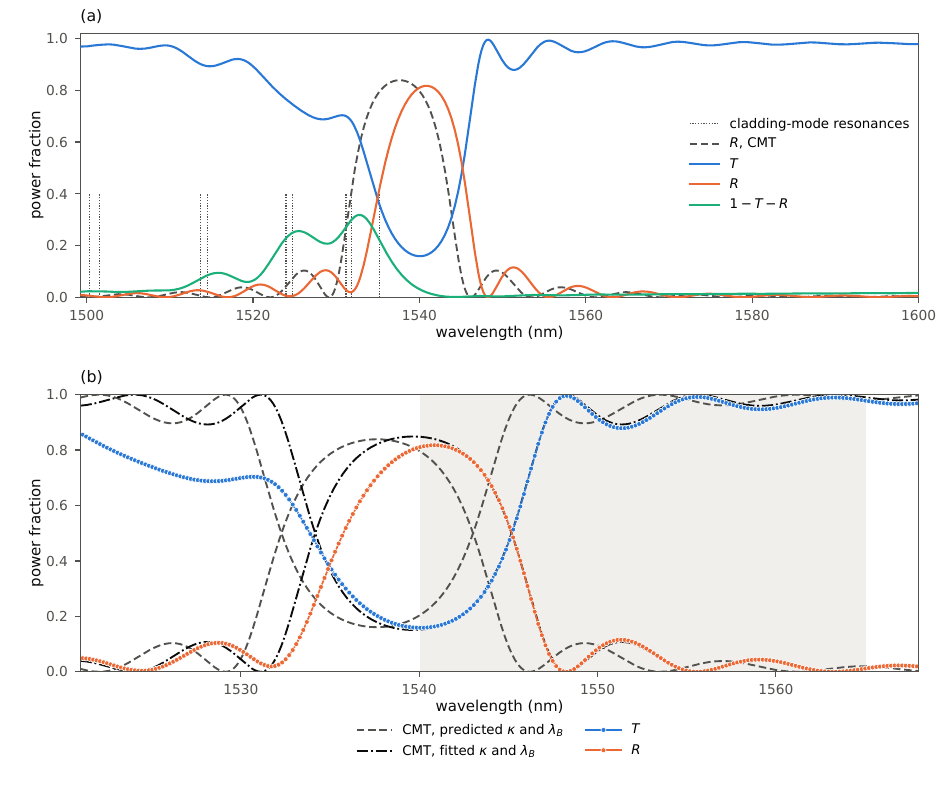}
  \caption{\HE{} transmission $T$, reflectance $R$ and loss $1-T-R$ of the $m=1$ simulation with the grating. (a)~Computed band, with the CMT reflectance for the vector \HE{} mode (dashed) and the backward cladding-mode resonances of the \SI{8}{\micro\metre} glass rod in vacuum (dotted), shifted by $+0.132\,\%$. (b)~Stop band, with CMT using $\kCMT$ and the CMT value of $\lambda_B$ (dashed) and with $\kappa$ and $\lambda_B$ fitted to $R$ and $T$ over the shaded window, from the transmission minimum to \SI{25}{\nano\metre} above it (dash-dotted).}
  \label{fig:spectrum}
\end{figure*}

The computed \HE{} spectrum is consistent with passivity, with $T+R\le0.9991$ at all sampled frequencies (Fig.~\ref{fig:spectrum}). The transmission minimum, 0.1587, lies at \SI{1540.06}{\nano\metre}, and the peak reflectance, 0.8175, reached at \SI{1540.86}{\nano\metre}, is $97.4\,\%$ of the CMT value 0.839.

The stop band sits at longer wavelengths than CMT predicts. A loss-free CMT fit to $R$ and $T$ over \SI{25}{\nano\metre} of the long-wavelength flank, starting at the transmission minimum, gives $\lambda_B=\SI{1539.66}{\nano\metre}$, $0.132\,\%$ above the CMT value (spanning $0.130$ to $0.137\,\%$ over windows of 10 to \SI{40}{\nano\metre}). Numerical dispersion in Yee-type Maxwell solvers has also been studied in other physical settings~\cite{huddleston2025}. The one-dimensional phase error of the Yee scheme~\cite{taflove2005} in a medium of index $n$ is
\begin{equation}\label{eq:yee}
  \frac{\delta\lambda_B}{\lambda_B} \simeq \frac{(kh)^{2}}{24}\left(1-\frac{S^{2}}{n^{2}}\right),
\end{equation}
and for $k=2\pi\neff/\lambda_B=\pi/\Lambda$, $h=(1/32)$~\si{\micro\metre}, $S=1/2$ and $n=\neff$ it gives $+0.126\,\%$ ($+0.143\,\%$ spatial and $-0.017\,\%$ temporal), accounting for nearly all of the shift. For a guided mode the spatial term converts a shift of the propagation constant at fixed frequency into a wavelength shift and carries the factor $\neff/n_g=0.9926$, which lowers it to $+0.142\,\%$ and the estimate to $+0.125\,\%$; the temporal term remaps the frequency directly. The periodic cell supports this attribution: the centers of its gaps move as $h^{2}$ and, with this factor, follow the closed form of the one-dimensional Yee dispersion~\cite{taflove2005} to $7\times10^{-4}$ percentage points at all three resolutions ($2.4\times10^{-3}$ without it). In the limit $h\to0$ the center lies $0.014\,\%$ above the CMT value of $\lambda_B$.

On the same flank the fit gives $\kappa=1.02\,\kCMT$ ($1.007$ to $1.030$ over the same windows), whereas the dip depth yields a smaller value: at $T=0.159$ and $T+R=0.970$, solving $T=1/\cosh^{2}(\kappa L)$ for $\kappa$ gives $1.005\,\kCMT$, and applying the same relation to $T/(T+R)$ gives $0.994\,\kCMT$. The two dip-based estimates bracket the CMT value in this empirical comparison, differing from it by at most $0.6\,\%$; normalizing by $T+R$ is a diagnostic rather than a rigorous elimination of multimode coupling. The flank fit gives a value about $2\,\%$ higher. Summed over the lattice, the Fourier component of the reconstructed star at $2\pi/\Lambda$ equals that of the design to $2\times10^{-5}$ on all core edges, and a one-dimensional Yee lattice carrying the \HE{} indices of $\varepsilon_1$ and $\varepsilon_2$ cores moves the stop band by $+0.125\,\%$ while raising coupling by only $\tan x/x-1-0.1\,\%=0.19\,\%$ ($x=\pi h/(2\Lambda)$). %
The band gap of the periodic grating constrains the origin of the flank excess. At 18.87, 33.96 and 64.15 points per micrometer the gap between the band edges at the zone boundary is 7.644, 7.552 and \SI{7.523}{\nano\metre}. The three values follow $a+bh^{2}$ to \SI{3e-4}{\nano\metre}; extrapolated along this law from the two finest grids, the gap tends to \SI{7.512}{\nano\metre} for $h\to0$, against \SI{7.598}{\nano\metre} for CMT. Converted to a coupling constant through $\kappa=\pi n_g\,\Delta\lambda/\lambda_c^{2}$, with the CMT group index $n_g$, the gap width $\Delta\lambda$ and the gap center $\lambda_c$, the gap corresponds to $0.988\,\kCMT$ in the limit and, on the same law, to $0.992\,\kCMT$ at 32 points per micrometer. The periodic medium thus couples $1.2\,\%$ less strongly than single-mode CMT for the vector \HE{} mode, and the lattice, axial and transverse together, raises its coupling by $0.35\,\%$ at the resolution of the spectra. The dip-based estimates agree with the periodic cell to within $0.2$ to $1.3\,\%$, whereas the flank fit exceeds it by $2.8\,\%$ ($1.5$ to $3.9\,\%$ over the fit windows). The flank excess is therefore neither a property of the coupling of the periodic medium nor an effect of its transverse discretization. It arises in the finite grating, at its ends and in the leads, or in the uniform single-mode model used for the fit (finite-cell corrections to a Bloch-mode description have the same origin in photonic crystal microcavities~\cite{oguz2026discrete}). Separating the two requires spectra of the finite grating at finer resolution and for several lengths. The spectrum reported here was computed at one resolution, so its transmission minimum, the flank fit and the side-lobe heights are single-resolution values.

On the short-wavelength side the fundamental-mode power deficit $1-T-R$ reaches 0.318 at \SI{1532.7}{\nano\metre}. Its maxima are consistent with contra-directional coupling of the forward \HE{} mode into backward cladding modes of azimuthal order $\nu=1$ of the \SI{8}{\micro\metre} glass rod, phase-matched at~\cite{erdogan1997cladding}
\begin{equation}\label{eq:phasematch}
  \lambda_j = \bigl(n_{\mathrm{HE}_{11}} + n_{\mathrm{cl},j}\bigr)\,\Lambda
\end{equation}
(Table~\ref{tab:clad}). For the low-order pairs the observed maxima lie 0.7 to \SI{2.2}{\nano\metre} to the long-wavelength side of the predictions because the core, omitted in the rod model, raises the cladding-mode indices. The upper band edge of CMT (\SI{1533.84}{\nano\metre}) lies $0.21\,\%$ in frequency below the cladding light line $2n_{\mathrm{cl}}\Lambda=\SI{1530.63}{\nano\metre}$, with the strongest loss maximum falling between the two. Beyond \SI{2}{\nano\metre} above the transmission minimum the loss stays at or below 0.017, while the loss-band tail leaves $1-T-R=0.030$ at the transmission minimum, comparable to the $2.6\,\%$ deficit of the peak reflectance against CMT, which is reached \SI{0.8}{\nano\metre} further to the long-wavelength side. A loss-ignoring fit across the whole band returns $\kappa=0.905\,\kCMT$, reflecting this cladding-loss bias rather than weaker coupling. A projection onto the cladding modes or a complete flux balance would show whether these modes carry the whole deficit; the present simulations provide neither.

\begin{table*}[t]
  \centering
  \caption{Backward cladding-mode resonances. Predicted: $n_{\mathrm{HE}_{11}}$ of the averaged grating fiber and $n_{\mathrm{cl},j}$ of a two-layer rod (glass of index 1.4440 in vacuum, core omitted), shifted by $+0.132\,\%$. Observed: maxima of $1-T-R$.}
  \label{tab:clad}
  \begin{tabular}{@{}lll@{}}
    \toprule
    Predicted $\lambda_j$ (nm) & Observed maximum (nm) & $1-T-R$ \\
    \midrule
    1535.22; 1531.88 / 1531.19 & 1532.71 & 0.318 \\
    1524.72 / 1523.98 & 1525.43 & 0.256 \\
    1514.56 / 1513.65 & 1515.89 & 0.095 \\
    1501.51 / 1500.34 & 1501.52 / 1500.20 & 0.023 / 0.023 \\
    \bottomrule
  \end{tabular}
\end{table*}

The side lobes on the long-wavelength side sit within \SI{0.25}{\nano\metre} of the fitted CMT positions, but are 7 to $16\,\%$ higher (the first reaches 0.116 against 0.108). An effective-index transfer-matrix model built on the \HE{} effective indices of $\varepsilon_1$ and $\varepsilon_2$ fibers shows that replacing the $\varepsilon_1$ leads with the averaged grating index changes the first side lobe by less than $10^{-5}$, lattice face sampling (with its 25-period superperiod) raises it by $0.6$ to $1.2\,\%$, and solving the sampled grating on the 1D Yee lattice raises it by another $1.3\,\%$. %
The remaining excess, common to all side lobes on that side, has the same origin as the flank excess of the coupling: the finite grating or the uniform model, not the periodic medium. The present data do not separate the two.

\section{Discussion: The constitutive map as a learning target}\label{sec:learning}

A surrogate model replaces a full-wave solve with a fast learned map. Unconstrained field-to-field models such as standard neural operators~\cite{li2021} approximate the solution and do not enforce the conservation laws by construction. The premetric split of Secs.~\ref{sec:premetric} and~\ref{sec:complex} suggests a narrower target: a model can learn only the Hodge stars---the map from $(e,b)$ to $(d,h)$---while keeping the exact incidence matrices, in the spirit of data-driven exterior calculus~\cite{trask2022}. The constitutive operator may be predicted from geometry and material descriptors, independently of the exciting field for a linear medium; the cochains $e$ and $b$ are then the arguments of the predicted operator. A field-dependent star would in general define a nonlinear constitutive law.

What such a model guarantees depends on how the star is parameterized. For any predicted star, the incidence identities preserve the magnetic and charge-conservation constraints for solutions of the compatible discrete equations, with consistent sources, initial and boundary data, and up to the accuracy of the solve. Eliminating $b$, $h$ and $d$ leaves one equation for $e$ in each sector,
\begin{equation}\label{eq:Am}
\begin{gathered}
 A_m\, e = \ii\wt\, j,\\
 A_m = \dd_1(m)\Hadj\,\star_{\mu^{-1}}\,\dd_1(m)
 - \wt^{\,2}\,\star_\varepsilon .
\end{gathered}
\end{equation}
If the predicted stars are transpose-symmetric and the same in the two opposite azimuthal sectors (with compatible reciprocal boundary operators), then $A_m^{\mathsf{T}}=A_{-m}$, because $\dd_1(-m)=\overline{\dd_1(m)}$. This is the discrete Lorentz reciprocity relation. If the stars are also real, time independent and positive definite outside the absorbing layer, the lossless device part of $A_m$ is Hermitian and the source-free semi-discrete energy
\begin{equation}\label{eq:energy}
  \mathcal{E} = \tfrac{1}{2}\left(e\Hadj\star_\varepsilon\, e + b\Hadj\star_{\mu^{-1}}\, b\right)
\end{equation}
is conserved for a closed system. For an open system its time derivative equals the input power minus the outgoing boundary flux. This follows from the paired semi-discrete updates $\dot b=-\dd_1e$ and $\star_\varepsilon\dot e=\dd_1\Hadj\star_{\mu^{-1}}b-j$ and the adjoint relation; boundary fluxes must be accounted for. With passive absorbing boundaries and consistent modal normalization this implies $T+R\le1$. A fully discrete leapfrog scheme requires an appropriate stability bound and a staggered-time energy identity; Eq.~\eqref{eq:energy} is not itself an exact fully discrete invariant. Fields and spectra then follow from one sparse linear solve per frequency using exact topological operators.

Losses and dispersion fit the same framework. Writing each star as $S=S'+\ii S''$ with $S'$ and $S''$ Hermitian, the time-averaged power absorbed on the device edges and faces is
\begin{equation}\label{eq:pabs}
  P_{\mathrm{abs}} = \tfrac{1}{2}\,\wt\left(e\Hadj\,\star''_{\varepsilon}\,e - b\Hadj\,\star''_{\mu^{-1}}\,b\right),
\end{equation}
so keeping $\star''_{\varepsilon}$ positive semidefinite and $\star''_{\mu^{-1}}$ negative semidefinite ensures $P_{\mathrm{abs}}\ge0$ and $T+R\le1$ frequency by frequency (reducing to lossless conservation when $S''=0$), for positive sampled frequencies, provided the boundary operators are also passive. For dispersive time-domain models, causality, the associated frequency-domain analyticity and a suitable passive realization must be imposed; frequency-by-frequency signs alone do not suffice.

The reconstructions of Sec.~\ref{sec:star} supply a candidate training target: over $2\times10^{6}$ edges per simulation together with their cochains $(e,b,h,d)$. Because the star equals the design permittivity away from interfaces, all nontrivial structure resides on boundary-adjacent edges, depending only on subpixel cut fraction, interface orientation, and adjacent permittivities---making a local surrogate a learned generalization of subpixel smoothing~\cite{farjadpour2006,kottke2008}. Since a single device samples only a few interface cut fractions (two at the core boundary, one at the glass--vacuum boundary, and a 25-period axial offset cycle), training a generalizable local map requires varying the core radius and grating period across a family of geometries. Alternatively, one could fit a constitutive operator to finer-grid reference fields to compensate for numerical dispersion, such as the Bragg shift of Sec.~\ref{sec:spectrum}. Whether a local, frequency-independent diagonal correction suffices across frequencies, modes and geometries must be tested; a nonlocal or dispersive operator may be needed.

The natural next step towards an analytical optical model is to separate the continuum constitutive map $Y\star_g$ from its discrete realization. In the isotropic bulk region the same $n(r,z)$ determines the optical metric and, for $\mu=1$, the admittance. In contrast, fitting the interface-averaged electric star and the magnetic star by a common local spacetime metric requires additional compatibility conditions. For a local reciprocal medium without magnetoelectric terms, the metric-plus-admittance closure condition requires the permittivity and permeability tensors to be proportional in a common spatial basis (equivalently, the product of permittivity and inverse permeability must be proportional to the identity); anisotropic effective permittivity with isotropic permeability does not generally satisfy it. A geometric surrogate may therefore first predict a positive index profile and construct both continuum constitutive factors, followed by a consistent discretization; more general numerical interface corrections should be distinguished from the continuum metric. This is a prospective extension, not a result of the present simulations.

\section{Conclusions}\label{sec:conclusions}

On the cylindrical Yee lattice the electrodynamics of a fiber Bragg grating separates into exact topological laws for the cochains of $E$, $B$, $D$ and $H$ and a constitutive map that can be reconstructed from the solver's own fields. For a 200-period grating the solver's fields satisfy the discrete Faraday and Ampère laws to better than $5\times10^{-7}$. Reconstructed in diagonal form, the constitutive map is averaged anisotropically at radial interfaces and point-sampled at the grating faces. In the \HE{} sector the spectrum agrees with CMT once two effects are included: a $+0.13\,\%$ Bragg shift that matches the Yee phase error, and a fundamental-mode power deficit of up to $32\,\%$ on the short-wavelength side, consistent with backward cladding-mode coupling. The two dip-based coupling estimates agree with the CMT value to within $0.6\,\%$; a fit to the long-wavelength flank returns a value $2\,\%$ higher. The coupling constant obtained from the band gap of the infinite periodic grating, $0.992\,\kCMT$ at the same resolution and $0.988\,\kCMT$ in the continuum limit, does not show this excess, which therefore belongs to the finite grating or to the uniform model used for the fit.

The reconstructed constitutive operators provide a possible training target for structure-preserving surrogate models. The sector construction can be extended to other rotationally symmetric devices with appropriate axis and boundary treatments. Taken with the flat connection of the laboratory, the optical metric defines a symmetric teleparallel geometry whose non-metricity sits on the same interfaces as the structure of the reconstructed star.

In the Cartesian coincident gauge, the metric determines the local non-metricity, and the Hodge map of the optical metric transmits geometric information to the Maxwell field. For the non-magnetic medium the additional admittance factor is fixed by the index profile and is retained in the variational formulation. The present work establishes the numerical constitutive structure needed for a subsequent analytical treatment of light propagation in geometrically modelled photonic structures. It does not yet derive a geometric defect field equation or an analytical solution of the full cylindrical grating.

The two traces of the non-metricity yield the Weyl-invariant one-form $W=Q-4P$, which equals the admittance gradient $\dd\ln Y$ for the static non-magnetic optical conformal class at the fixed laboratory connection. The resulting Maxwell equation is equivalent to the original constitutive formulation on smooth profiles, with the latter retained in weak form at interfaces. This geometric reformulation and the separate physical similarity of the non-dispersive device require no dynamical gravity assumption.

The physical scale invariance of both the continuous and discrete equations allows us to use the numerical results at one length scale as a reference for experiments and fabrication at other length scales. This is valid under the similarity conditions discussed in Secs.~\ref{sec:premetric} and~\ref{sec:complex}; in particular, material dispersion must be taken into account when the wavelength is changed. The Weyl invariance of $W$, on the other hand, allows us to relate the material inhomogeneity to the non-metricity independently of the choice of the conformal representative of the optical metric at fixed affine connection.

The main geometric outcome is thus a direct correspondence from the prescribed photonic crystal to its optical metric and, at the fixed laboratory connection, to its non-metricity. For the non-magnetic grating, Eqs.~\eqref{eq:optical} and~\eqref{one-forms_under-weyl} give $W=Q-4P=\tfrac12\dd\ln\varepsilon$, which is supported at the material interfaces for the piecewise-constant permittivity profile. The continuum construction and the reconstructed discrete constitutive operators provide complementary geometric descriptions of the same device, without assuming that all interface-averaged operators arise from a single optical metric. The reverse problem of designing photonic structures from prescribed geometric data is left to subsequent work.

\begin{acknowledgments}
The authors gratefully acknowledge the support of the Material Physics Simulation Laboratory at Pamukkale University. This work was supported by the Istanbul Okan University Scientific Research Projects Coordination Unit (IOU BAP) under Project No.~OBAP2026010006, and by the Pamukkale University Scientific Research Projects Coordination Unit (PAU BAP) under Project No.~2025ALDEP037. Computing resources were provided by the National Center for High Performance Computing of Turkey (UHeM) under grant number 5027772026.

\end{acknowledgments}

\section*{Declaration of competing interest}
The authors declare that they have no known competing financial interests or personal relationships that could have appeared to influence the work reported here.

\section*{Data availability}
The data that support the findings of this study and the code that reproduces the tables and figures are openly available in Zenodo at \url{https://doi.org/10.5281/zenodo.25304992}~\cite{gokcan2026data}. The files and the source of each reported value are listed in the Supplemental Material~\cite{supplemental}. The full field recordings are available from the authors on reasonable request.

\bibliography{refs}

\end{document}